\documentclass{optica-article}

\journal{opticajournal} 

\articletype{Research Article}

\usepackage{lineno}

\usepackage{hyperref}
\usepackage{siunitx}
\usepackage{graphicx,caption}

\usepackage{siunitx}
\DeclareSIUnit\torr{Torr}
\DeclareSIUnit\amagat{amg}

\usepackage{float}

\usepackage{xcolor}
\definecolor{mygreen}{rgb}{0,0.5,0}
\definecolor{mygrey}{rgb}{0.5,0.5,0.5}
\definecolor{myred}{rgb}{0.75,0,0}
\definecolor{myblue}{rgb}{0,0,0.75}
\definecolor{mymagenta}{cmyk}{0,1,0,0.12}
\definecolor{mycyan}{cmyk}{1,0,0,0.12}
\definecolor{myorange}{rgb}{1.0,0.5,0} 
\definecolor{myviolet}{rgb}{0.6,0.15,0.6}
\definecolor{mybrown}{cmyk}{0,0.50,1,0.41}

\usepackage[normalem]{ulem}

\begin{document}

\title{Laser writing and welding of all-glass vapor cells for optically pumped magnetometers}

\author{Y. Taheri Mazinani\authormark{1}, P. Chettri \authormark{2}, D. Nodop\authormark{3}, R. Viljoen\authormark{2}, D. Sera\authormark{1}, V. Tamborra\authormark{2},  V.G. Lucivero\authormark{1,2}}

\address
{\authormark{1}Dipartimento Interuniversitario di Fisica, Universit\'{a}
degli Studi di Bari Aldo Moro, 70126 Bari, Italy\\
\authormark{2}QSENSATO Srl, Via Giovanni Amendola 173, 70126 Bari, Italy\\
\authormark{3}Günter Köhler Institute for Joining Technology and Materials Testing, Ernst-Ruska-Ring 3, 07745 Jena, Germany\\
}


\email{\authormark{*}vito.lucivero@uniba.it} 


\begin{abstract*} 
We report scalable manufacturing of all-glass atomic vapor cells combining 3D femtosecond laser irradiation followed by chemical etching (FLICE) with localized fs laser welding and activation. We demonstrate the preform fabrication of multi-design laser-written vapor cells (LWVCs) on a 4-inch fused silica wafer and execute fs laser welding under atmospheric conditions. Using the same fs laser source for both glass microwelding and surface ablation of cesium dispenser pills, we selectively getter reactive oxygen while preserving $\eta \approx 0.63\text{ amg}$ of $\text{N}_2$ buffer-gas pressure, measured via absorption spectroscopy 
We report the optimization of a zero-field resonance optically pumped magnetometer using a laser-welded LWVC, reaching a picotesla level magnetic sensitivity. This hybrid FLICE and laser-welding platform establishes a scalable pathway for fabricating arbitrary, all-dielectric 3D cell geometries tailored for integrated quantum sensors, including multi-axis magnetometers, microfluidic quantum platforms, atomic gyroscopes and Rydberg-atom electrometers. 
\end{abstract*}

\section{Introduction}
Microfabricated vapor cells enable highly sensitive and portable atomic devices \cite{Kitching2018} including atom-based quantum sensors of electromagnetic fields \cite{Budker2007,Kitching2025}, atomic frequency references \cite{Hummon2018}, clocks \cite{Knappe2004}, and gyroscopes \cite{Jiang2018}. The current widely used fabrication method of miniaturized micro-electro-mechanical system (MEMS) vapor cells relies on hybrid anodic bonding between Si and glass wafers occurring at high temperatures and high voltages. While Si-glass MEMS vapor cells can be fabricated on a wafer level \cite{Gozzelino2025,Li2025}, all-glass vapor cells present several advantages such as multiple optical access due to full transparency to alkali-resonant wavelengths and improved robustness due to homogeneous and hermetic glass-to-glass bonding. Multiple optical access \cite{Yu2024,Peroux2025a} is required in many applications of optically pumped magnetometers (OPMs), especially in those that require sensitivity at the femtotesla level, such as the ones used for vector magnetometry \cite{Liu2023} or triaxial magnetoencephalography (MEG) \cite{Boto2022}. All-dielectric cells also benefit Rydberg-atoms-based RF electrometry \cite{ArtusioGlimpse2026} to minimize electric field distortion. 
A novel fabrication method based on femtosecond laser irradiation followed by chemical etching (FLICE) has been recently reported \cite{Lucivero:22}. Such laser-written vapor cells (LWVCs) have been applied to saturated absorption spectroscopy and optical magnetometry \cite{Zanoni2024}. The three-dimensional flexibility of the LWVC platform enables geometries that are hard to realize using conventional MEMS technologies. For example, it permits the fabrication of extended voids and channels whose length is not constrained by a Si wafer thickness, as in MEMS cells, but rather by the wafer's longitudinal dimensions. Furthermore, multiple atomic channel can be inscribed as well as combined with microfluidic channels on a single glass chip for lab-on-chip quantum sensing applications \cite{Allert2022}. While LWVCs have been sealed using UV curing glue to date, an outgassing free sealing procedure \cite{Peroux2025} is needed to combine the 3D versatility of direct laser writing with enhanced thermo-mechanical robustness and long-term stability, enabling a scalable pathway for all-glass laser-written vapor cells and their wide deployment in portable quantum sensors \cite{Brown2025}.
Furthermore, conventional dispenser activation or post-filling sealing schemes often introduce additional thermal load, require separate heating or vacuum/gas-manifold hardware, or risk depleting reactive buffer gases such as $\text{N}_2$.

Here we report wafer-level fabrication of preforms by FLICE process and room temperature laser welding of individual LWVCs combined with fs laser ablation of Cs dispenser pills using the same ultrafast laser source. Performing welding and dispenser activation with a single fs laser under ambient conditions enables selective gettering of $\text{O}_2$ while retaining a high $\text{N}_2$ buffer-gas pressure, which we quantify by $D_1$ absorption spectroscopy and leverage to suppress wall-collision spin relaxation. We characterize an individually sealed LWVC by absorption spectroscopy and use it in a full experimental setup for a zero-field resonance (ZFR)-based optically pumped magnetometer. Due to the preserved and near-optimal buffer gas pressure, we minimized the full relaxation rate and optimized the magnetometer signal's sharpness and sensitivity. The FLICE process combined with femtosecond laser welding of LWVCs, described in this work, can be extended to both evacuated and pressure tight vapor cells on a wafer level, tailoring different quantum sensing applications thanks to the 3D versatility and multiple optical access provided by the fabrication process. 

\begin{figure}[H]
\centering
\captionsetup{width=1\linewidth}
\includegraphics[width=1\textwidth]{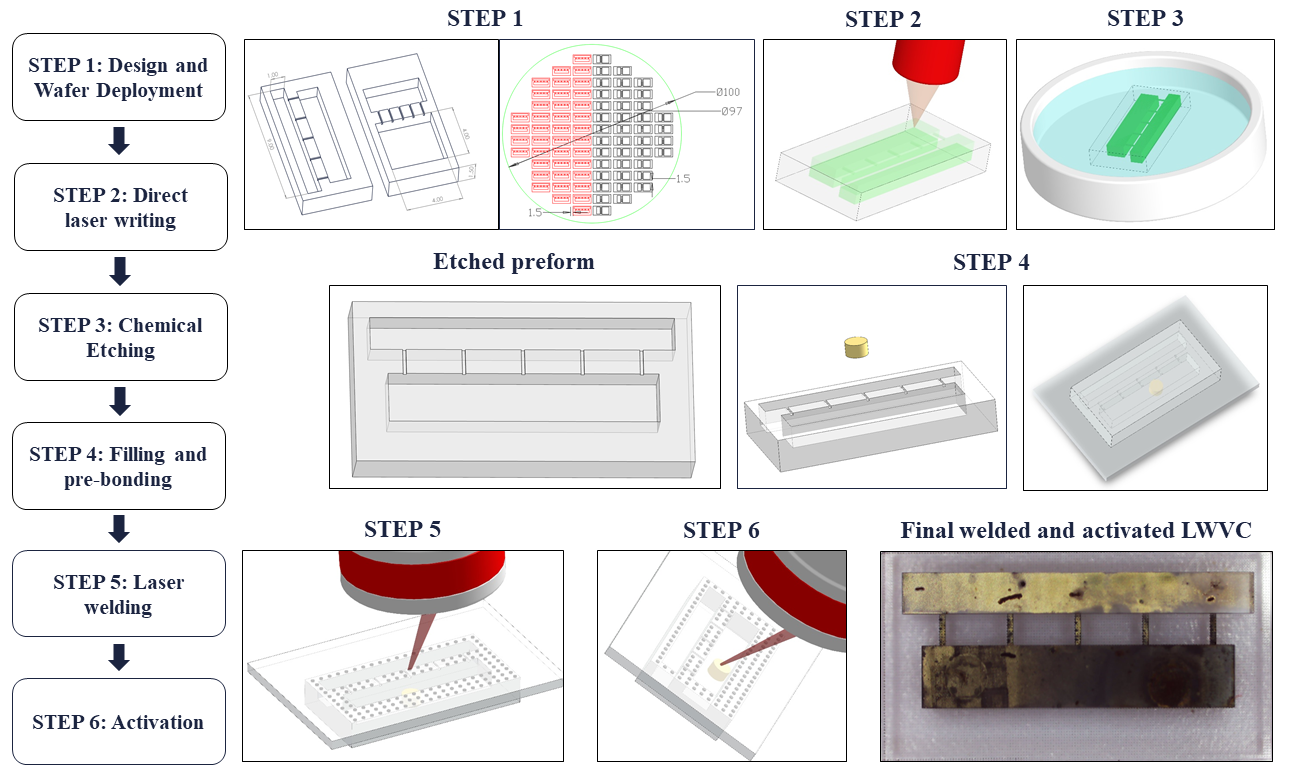}
\caption{\textbf{Key steps for the rapid prototyping of laser-written and welded vapor cells}. Step 1 involves designing the LWVC geometry in a 3D CAD environment and exporting it in vector format for use with direct laser patterning software. This can be scaled on a wafer level with multiple designs. In step 2, a femtosecond laser is scanned through the fused silica substrate to inscribe the predefined three-dimensional cell geometry, locally increasing the etch rate of the irradiated regions. In step 3, selective wet chemical etching preferentially removes the laser-modified material at a higher rate than the unexposed glass, yielding a structured glass preform that reproduces the designed geometry (a typical etched preform is shown). In step 4, an alkali-metal dispenser pill is placed within the reservoir, and the preform is brought into direct contact with a transparent glass substrate to form a pre-bonded LWVC prior to sealing. In step 5, an elongated femtosecond-laser focus is aligned with the interface between the filled preform and the closing substrate, and the two components are spot-welded in a grid pattern to form a hermetic seal. Finally, in step 6, the alkali-metal dispenser is laser-ablated by the same femtosecond laser to release cesium vapor.}
\label{fig:ProcessFlow}
\end{figure}

\section{Design and fabrication}
All-glass LWVCs are realized using fused silica substrates. The fabrication process flow \cite{LWVCPatent} is described in (Fig. \ref{fig:ProcessFlow}) and it includes direct laser writing, chemical etching, alkali-metal dispensing, pre-bonding, femtosecond laser welding and dispenser activation. In the following we describe the individual process steps.

\subsection{Design and fabrication by FLICE}

The LWVC geometries are designed in a 3D CAD environment. A multi-chamber cell body consists of a sensing chamber and a reservoir chamber interconnected by microstrainers. While the FLICE process can be applied to a variety of transparent materials, including borofloat and aluminosilicate, fused silica pristines were selected for their wide optical transparency from the deep UV to the near infrared. 
In this work, the three-dimensional glass preforms were structured by FEMTOPRINT SA \cite{FemtoPRINT} using a proprietary production system (FEMTOPRINT f200 aHead). In this process, a tightly focused femtosecond laser is scanned along the programmed writing trajectories through the fused silica substrate, locally altering the material properties through nonlinear absorption. In particular, the laser-modified regions exhibit a substantially higher etching rate than the unmodified glass: a selectivity of up to 1000 can be achieved, allowing the fabrication of complex 3D structures with high aspect ratios. The inscribed substrates were subsequently subjected to selective wet chemical etching, thereby transforming the laser-written patterns into physical voids within the glass. The laser writing and etching parameters were optimized to achieve a balance between overall process efficiency and final surface quality, while minimizing the surface roughness of the resulting machined surfaces. 

\begin{figure}[htbp]
\centering\includegraphics[width=0.9\textwidth]{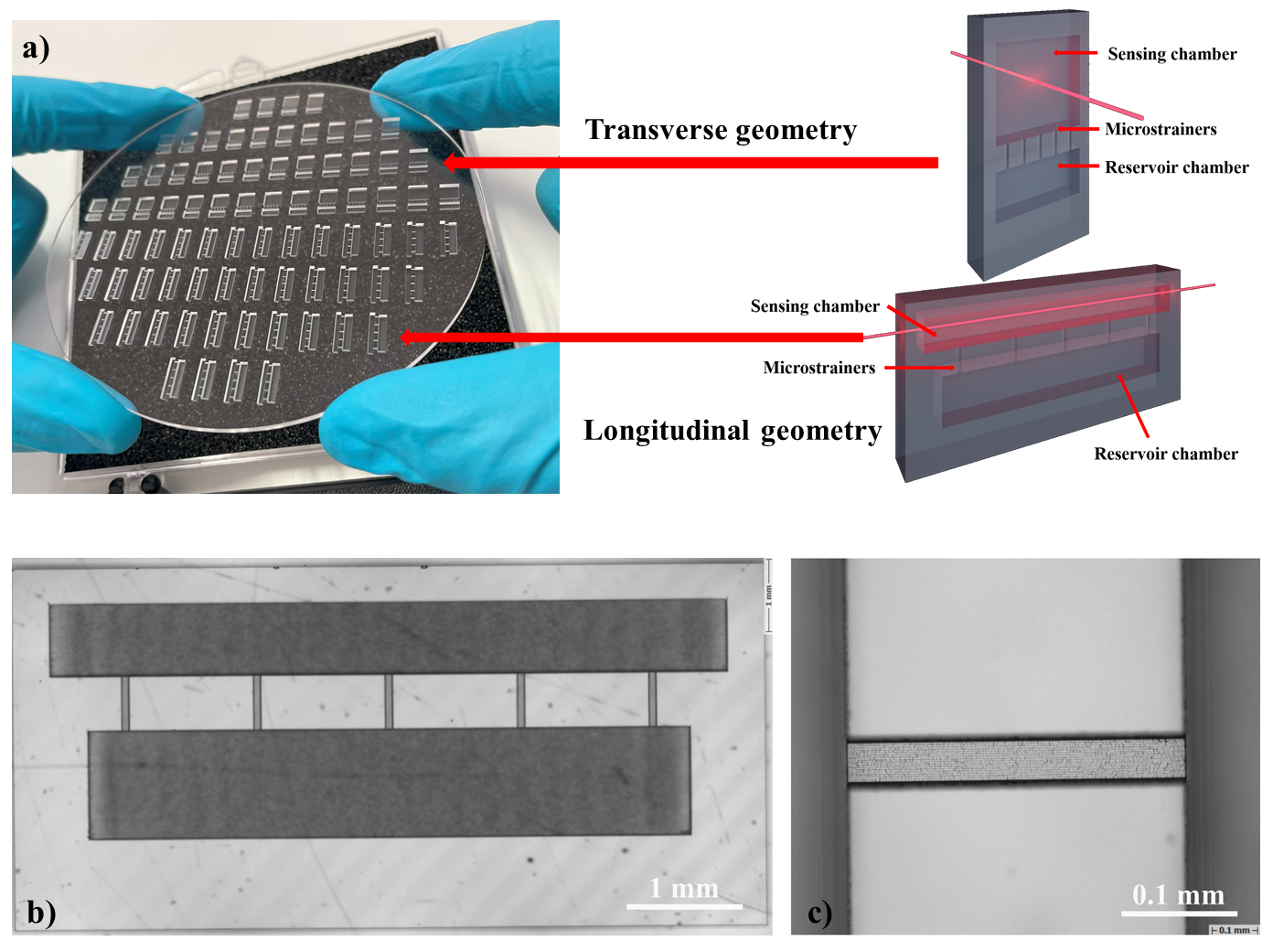}
\caption{(a) A wafer including 84 laser-written vapor cells with two designs, depicted in the top right, with transverse and longitudinal optical access, respectively. (b) Microscopic image of the longitudinal LWVC, used in the magnetometry experiment, after chemical etching. (c) Magnified microscopic image of the microstrainer connecting the sensing channel to the reservoir channel.}
\label{fig:WaferInspection}
\end{figure}

In this specific run the process yielded cell preforms with two designs: a longitudinal configuration with a sensing channel of length $l_z=9$ mm and 1 mm$^2$ cross section ($l_x=l_y=1$ mm) and a second transverse configuration with a square sensing chamber ($l_x=l_y=4$ mm) and $l_z=1$mm interaction length. The sensing chamber and reservoir are connected with 5 microstrainers each with dimensions of 100\,{\textmu}m x 200\,{\textmu}m x 1\,mm. Both longitudinal and transverse geometries are arranged in the two halves of a 4-inch fused silica wafer, shown in Fig. \ref{fig:WaferInspection}a, and all subjected to the described FLICE process. This demonstrates the first wafer-scale fabrication of LWVCs with multiple, distinct geometries in a single process run. The resulting wafer and the cell desings are shown in Fig. \ref{fig:WaferInspection}. 
The cells are inspected with an optical profilometer to measure the roughness of the optical windows, yielding an average roughness $S_a = 189 nm$. Microscopy typical details of a cell and microstrainers after chemical etching are shown in Fig. \ref{fig:WaferInspection}b-c. Surface roughness on exposed or pre-bonding glass faces can be substantially reduced (down to 15 nm RMS) after chemical etching via thermal annealing \cite{Sala2021} or CO$_2$ laser polishing \cite{Weingarten2017}.



\subsection{Filling, laser welding and activation}

\begin{figure}[htbp]
\centering
 \captionsetup{width=\columnwidth}
 \includegraphics[width=1\textwidth]{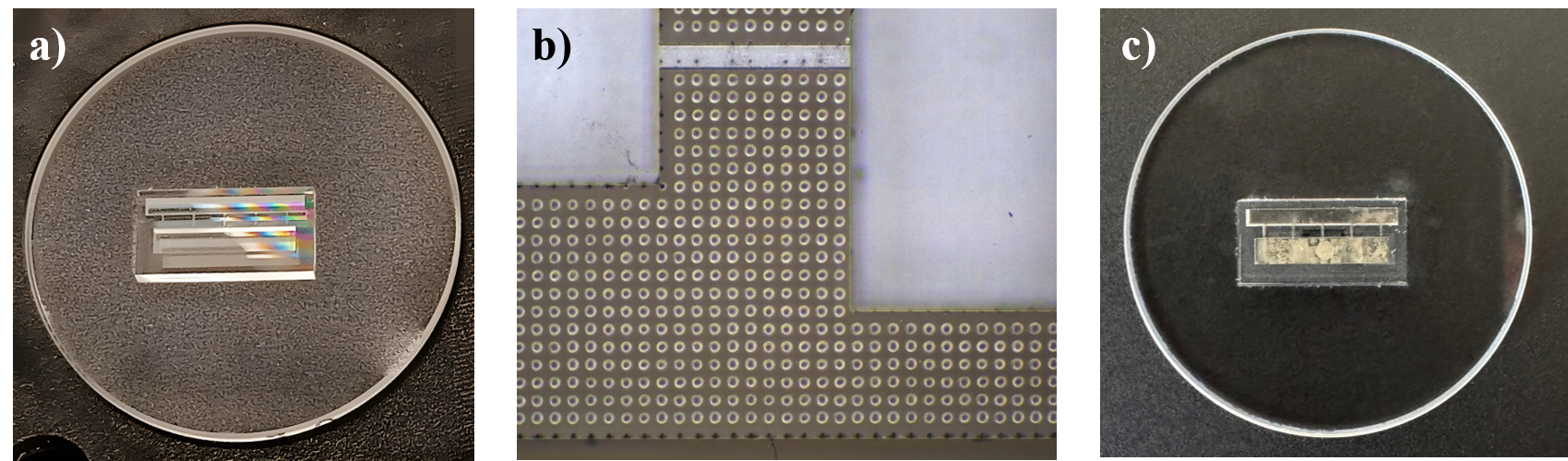}
\caption{a) Partially optically contacted items prior to femtosecond laser welding. b) Microscopic detail of the welded area along the two glass substrates. Over the entire area, no errors, air bubbles or channels were visible. c) Laser-written preform after femtosecond laser welding to the bottom round substrate.}  
\label{fig:welding}
\end{figure}

After the FLICE process the glass preforms are filled with alkali-metal-vapor precursors. In this work we used cesium dispenser pills (SAES CS/AMAX/PILL/1-0.6). The preforms and the bottom glass substrates were cleaned under clean-room conditions using a mixture of isopropanol and acetone and lens cleaning tissue. A first optical contact bonding is achieved by gently pressing the LWVC bodies onto the glass plates. Subsequent sealing by ultrafast laser welding of the LWVC is performed under atmospheric conditions at low air humidity. We observed that error-free welding without any visible gaps in the contact area is possible even when optical contacting of the contact area was incomplete, as shown in prior work \cite{Nodop2026}. Optically contacting only about a quarter of the area proved to be sufficient, as can be seen in Fig. \ref{fig:welding}(a). However, it is essential that the welding process starts from the optically contacted region and then progresses toward the remaining gap, which would then be closed by the welding process. The laser (wavelength 515 nm, pulse frequency 1 MHz, pulse duration 700 fs, average power 5 W) was operated in the point and shoot mode to achieve spot welds arranged in a quadratic array. The distance of the welding spots is 0.1 mm in x- and y-direction, while the diameter and length of the spot welds is 0.05 mm and 0,75 mm respectively (Fig. \ref{fig:welding}(b)). A quadratic array of spot welds delivers the highest tensile strength among other welding geometries \cite{Nodop2026}. The welded area did no show any errors, air bubbles or visible channels connecting the cell to the outside under the microscope, as shown in Fig. \ref{fig:welding}(c). 

In contrast to prior activation approaches, including continuous-wave (CW) laser heating schemes where nitrogen uptake can occur \cite{Lucivero:22} and even be exploited to tune buffer-gas pressure with resolution as low as 1 Torr via activation duration \cite{Dyer2023}, we activated the Cs pills using the same femtosecond (fs) laser source used for welding the two glass substrates. We found that fs laser surface ablation of the Cs pills enables selective gettering of oxygen while preserving the $\text{N}_2$ buffer gas. Rather than driving prolonged bulk heating that promotes $\text{N}_2$ absorption or chemical degradation, localized fs laser ablation rapidly couples energy to the pill surface to release cesium and getter reactive oxidizing species while retaining the $\text{N}_2$ partial pressure within the sealed cell. This is beneficial for high-sensitivity OPMs with miniaturized vapor cells due to the reduction of depolarizing collisions with the walls, as reported and discussed in the following Section (\ref{sec:SpecMag}).

\section{Spectroscopy and zero-field magnetometry}
\label{sec:SpecMag}
In this section, we describe the spectroscopy characterization to determine the buffer-gas pressure and the sensitivity optimization of a zero-field resonance (ZFR) based OPM using the same laser-welded LWVC. 

\subsection{Absorption spectroscopy and buffer gas estimation}
\label{sec:AbsSpec}
\begin{figure}[htbp]
\centering
  \captionsetup{width=\columnwidth}
  \includegraphics[width=\columnwidth]{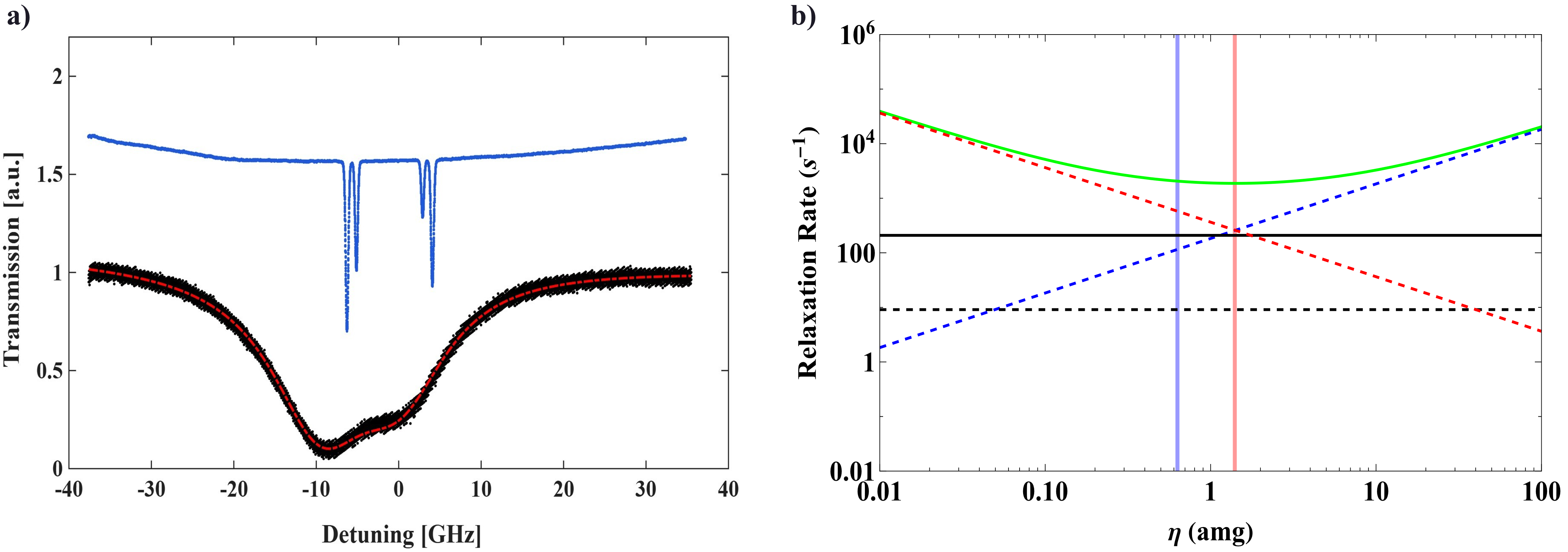}
\caption{Left: Absorption spectrum of the LWVC at $T = 90^{\circ}\mathrm{C}$ (black) with the corresponding Voigt profile fit (red dashed), alongside the reference cell spectrum (blue). Zero detuning corresponds to the $^{133}$Cs D1 line center. Right: Transverse relaxation rate contributions as a function of N$_2$ buffer-gas pressure: wall relaxation $\Gamma_{W}$ (red dashed), buffer-gas relaxation $\Gamma_{BG}$ (blue dashed), spin-exchange relaxation $\Gamma_{SE}$ (black solid), spin-destruction relaxation $\Gamma_{SD}$ (black dashed), and total relaxation $\Gamma_{dk}$ (green solid). The blue vertical line marks the operating pressure of the fabricated LWVC ($\eta \approx 0.63$~amg); the red vertical line marks the calculated optimum $\eta_{\text{opt}} = 1.41$~amg.}
\label{fig:spectrumfit}
\end{figure}

Absorption spectra are first acquired in unshielded environment to determine the N$_2$ buffer-gas pressure broadening and shift from the Cesium $6S_{1/2} \rightarrow 6P_{1/2}$ central transition of the D$_1$ line. The optical power transmitted through the LWVC sensing channel is detected while the frequency of a distributed Bragg reflector (DBR) laser  is scanned across the D$_1$ central transition ($894.592$ $\mathrm{nm}$) by slowly varying the injection current with a modulation frequency of $100$ $\mathrm{mHz}$ and a scan amplitude of $1\mathrm{V_{pp}}$, corresponding to a frequency excursion of approximately $\sim80 \mathrm{GHz}$. The frequency axis was calibrated using a high-resolution wavelength meter (Bristol Instruments 872 Wavelength Meter). The absorption spectrum $T(\nu)$, i.e. the transmitted intensity versus frequency, is analyzed using the Beer--Lambert law in combination with a Voigt line shape that accounts for both homogeneous and inhomogeneous broadening mechanisms:
\begin{equation}
T(\nu)=\exp\left[-n_{\mathrm{Cs}}\,r_e\,c\,f_{\mathrm{D1}}\,L\,
\mathcal{V}\left(\nu-\nu_0;\Delta\nu_L,\Delta\nu_D\right)\right].
\label{eq:transmission}
\end{equation}
where $n_{Cs}$ is the cesium atomic number density, $r_e = 2.82 \times 10^{-15}\,\mathrm{m}$ is the classical electron radius, $c$ is the speed of light,  $f_{D1} \approx 0.347$ is the oscillator strength of the Cs D$_1$ transition, $L = 9\,\mathrm{mm}$ is the fixed light-atoms interaction length, and $V(\nu - \nu_0; \Delta\nu_L, \Delta\nu_D)$ is the normalized Voigt profile centered at the resonance frequency $\nu_0$, with $\Delta\nu_L$ and $\Delta\nu_D$ the Lorentzian and Gaussian FWHM linewidths, respectively. 
A representative absorption spectrum at $90^\circ$C is shown in Fig.~\ref{fig:spectrumfit} (left) together with the best-fit model. The fit yields a Lorentzian linewidth of $\Delta\nu_L = 13.86$~GHz (FWHM) 
and N$_2$ pressure of $637$~Torr at $90^\circ$C ($\eta = 0.63$~amg) estimated using the Cs D$_1$--N$_2$ pressure-broadening coefficient reported in ~\cite{Andalkar2002,Seltzer2008}. This value is consistent within $\sim 12\%$ with the expected $\text{N}_2$  residual pressure of about $600$~Torr, confirming that the 
fs-laser pill ablation effectively getters $\text{O}_2$ without stripping the $\text{N}_2$ buffer gas required to slow atomic diffusion to the cell walls. The large uncertainty is due to different coefficients reported in literature to date \cite{Pitz2009,Ha2021}.


In optical magnetometry \cite{Budker2007}, the full transverse relaxation rate of the atomic spins is the sum of the relaxation induced by the optical fields, namely the pumping rate $R_{\mathrm{op}}$ and the probe-induced rate $R_{\mathrm{pr}}$, and the intrinsic relaxation rate ``in the dark'' $\Gamma_{dk}$, i.e.\ $\Gamma = R_{\mathrm{op}} + R_{\mathrm{pr}} + \Gamma_{dk}$~\cite{Budker2007,Seltzer2008}; here we focus on $\Gamma_{dk}$, which is set by the cell geometry and the buffer-gas pressure.
In Fig.~\ref{fig:spectrumfit} (right) we show the contributions to the full relaxation rate $\Gamma_{dk}$ calculated versus the $N_2$ buffer-gas pressure. The total transverse relaxation rate ``in the dark'' is expressed as the sum of four contributions \cite{Zanoni2024}:

\begin{equation}
    \Gamma_{dk}=\Gamma_W+\Gamma_{BG}+\Gamma_{SE}+\Gamma_{SD},
\end{equation}

where $\Gamma_W$ is the wall-collision relaxation rate, $\Gamma_{BG}$ is the relaxation rate due to Cs--buffer gas collisions, $\Gamma_{SE}$ is the spin-exchange relaxation rate between Cs atoms, and $\Gamma_{SD}$ represents spin-destruction collisions. The wall relaxation rate depends on the diffusion coefficient $D_0$ of Cs atoms in the buffer gas and the characteristic dimensions $\{l_x,l_y,l_z\}$ of the rectangular vapor-cell sensing chamber \cite{Zanoni2024}.

\begin{equation}
\Gamma_W=\Big[\Big(\frac{\pi}{l_x}\Big)^2+\Big(\frac{\pi}{l_y}\Big)^2 +\Big(\frac{\pi}{l_z}\Big)^2\Big]\frac{D_0}{\eta}\sqrt{\frac{T(\SI{}{\kelvin})}{273.15\SI{}{\kelvin}}},
\label{eq:WallsRateLWVC}
\end{equation}

As the nitrogen number density in \SI{}{\amagat} increases, $\Gamma_W$ decreases due to reduced atomic diffusion to the walls. Conversely, $\Gamma_{BG}$ increases approximately linearly with buffer-gas density due to the increasing collision rate between Cs atoms and buffer-gas molecules. The spin-exchange and spin-destruction contributions, $\Gamma_{SE}$ and $\Gamma_{SD}$, depend primarily on the Cs vapor density and therefore remain approximately constant over the considered pressure range. The competition between the decreasing wall-relaxation contribution and the increasing buffer-gas collision contribution results in a minimum of the total relaxation rate, defining the optimum buffer-gas density $\eta_{\mathrm{opt}}$. At the operating pressure of the manufactured cell ($\eta \approx 0.63$~amg, corresponding to $\sim 637$~Torr as obtained from the Voigt fitting), the relaxation rate due to diffusion to the walls is $\Gamma_{W} = 2\pi \times 578.1~\mathrm{s^{-1}}$, which adds to $\Gamma_{SE} = 2\pi \times 208.9~\mathrm{s^{-1}}$, $\Gamma_{BG} = 2\pi \times 115.5~\mathrm{s^{-1}}$, and $\Gamma_{SD} = 2\pi \times 9.09~\mathrm{s^{-1}}$, giving a total transverse relaxation rate ``in the dark'' of $\Gamma_{dk} = 2\pi \times 911.6~\mathrm{s^{-1}}$.

As shown in Fig.~\ref{fig:spectrumfit} (right), the minimum theoretical $\Gamma_{dk}$ occurs at a buffer-gas density of $\eta_{\mathrm{opt}} = 1.41$~amg, where $\Gamma_{dk} = 2\pi \times 734.8~\mathrm{s^{-1}}$.
This value is about $19.4\%$ smaller than the relaxation rate calculated at the actual filling pressure. Since the minimum lies on a broad plateau, the actual filling pressure remains reasonably close to the optimal condition.
The high buffer-gas pressure of 637~Torr therefore strongly suppresses spin relaxation due to diffusion and collisions with the walls, a necessary condition for high-sensitivity optically pumped magnetometers with microfabricated vapor cells~\cite{Zanoni2024}.

\subsection{ZFR optical magnetometry}
\begin{figure}[htbp]
\centering
 \captionsetup{width=\columnwidth}
 \includegraphics[width=\columnwidth]{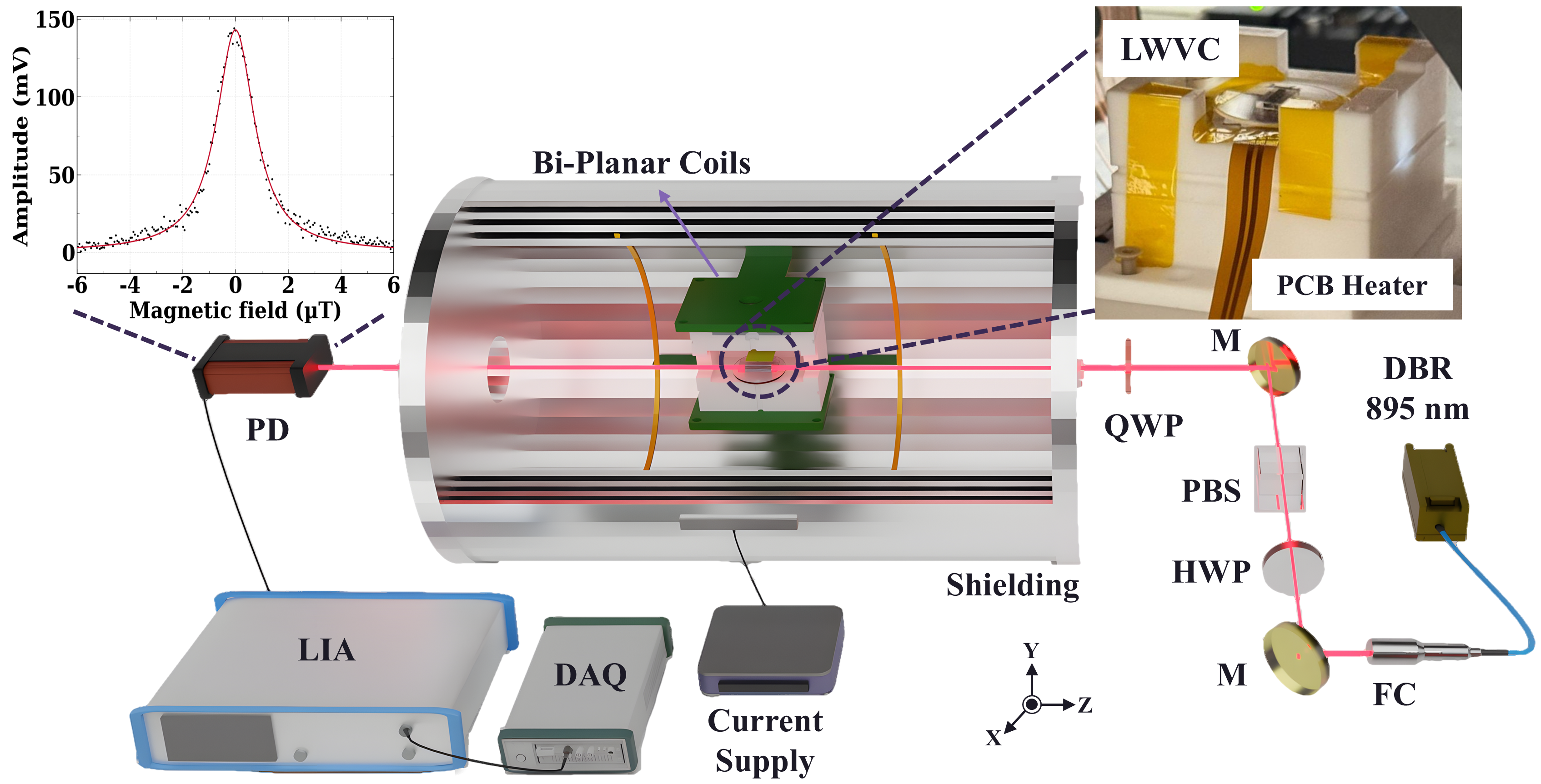}
\caption{Experimental setup for zero-field resonance optical magnetometry. The 895\,nm DBR laser light is fiber-coupled (FC), collimated, and steered by two mirrors (M) through a half-wave plate (HWP), a polarizing beam splitter (PBS), and a quarter-wave plate (QWP) before entering a four-layer mu-metal magnetic shield. Inside the shield, the beam passes through the laser-written vapor cell (LWVC), which is mounted on a PCB heater (upper-right inset). The LWVC sits at the centre of a set of bi-planar coils, driven by a function generator, which apply an AC modulation field to the cell. The transmitted light is detected by a photodiode (PD). The signal is demodulated by a lock-in amplifier (LIA) at the modulation frequency, and recorded by a data acquisition card (DAQ). The upper-left inset shows a representative zero-field resonance recorded as the magnetic field is scanned (dots), together with a Lorentzian fit (red line).}
\label{fig:ZFRsetup}
\end{figure}

The full experimental setup for a single-beam ZFR-OPM is illustrated in Fig.~\ref{fig:ZFRsetup}. The laser-welded LWVC is in thermal contact with a flexible polyimide PCB heater driven by a $\sim18$~kHz sinusoidal AC signal, enclosed in a Teflon housing, and placed inside a four-layer mu-metal magnetic shield (Twinleaf MS-1LF). The integrated shim coils, within the innermost shield layer, are driven by a 3-channel low-noise current source (Twinleaf CSB-50) to null residual magnetic fields below 1~nT. The temperature is stabilised to within ±0.1 °C using a custom Python–Arduino-based PID control system. A Type-K thermocouple interfaced with an MCP9600 amplifier provides temperature measurements, which are digitised and transmitted to a Python-based graphical user interface (GUI). A software-implemented PID algorithm then continuously adjusts the heater-drive amplitude by modulating the audio output level of the 18 kHz drive signal.

A distributed Bragg reflector (DBR) laser operating near 895~nm serves as pump beam, it propagates in free space through the LWVC and its frequency is tuned to give the best ZFR sharpness. Polarization optics and control electronics are located outside the magnetic shielding. 
A half-wave plate and a polarizing beam splitter serve as a power attenuator, while a quarter-wave plate gives circular polarized light for optical pumping \cite{HAPPER1972}. The light intensity transmitted through the LWVC is detected on a Si photodetector (Thorlabs PDA 100A2).
The transverse magnetic field is swept over a range of $\pm4~\mu\mathrm{T}$ at a frequency of $100~mHz$ (corresponding to a sweep period of $10$~s).
As the magnetic field is scanned, the resulting variation in atomic spin polarization along the beam axis, $P_z$, translates into a change in transmitted light intensity, detected with a photodetector whose output voltage $V(B)$ is a function of the applied magnetic field. This produces the Lorentzian-shaped zero-field resonance shown in Fig.~\ref{fig:ZFRsetup} and fit to the functional form:

\begin{equation}
V(B)=a+(b-a)\frac{\Delta B^2/4}{(B_x-B_0)^2+\Delta B^2/4},
\label{eq:ZFR_lorentzian}
\end{equation}

where $a$ denotes the voltage floor and $b$ the peak voltage of the resonance, so their difference $(b-a)$ sets the signal amplitude. The resonance position $B_0$ could slightly differ from zero in case of residual uncompensated fields. In the low-optical-depth regime, the FWHM linewidth $\Delta B$ is related to the total magnetic relaxation rate $\Gamma = \gamma \Delta B = R_{\rm{op}}+\Gamma_{dk}$ \cite{CastagnaPRA2011}, where $R_{\rm{op}}$ is the optical pumping rate and $\Gamma_{dk}$ is the relaxation rate ``in the dark''.
\begin{figure}[htbp]
\centering
\captionsetup{width=\columnwidth}
\includegraphics[width = \textwidth]{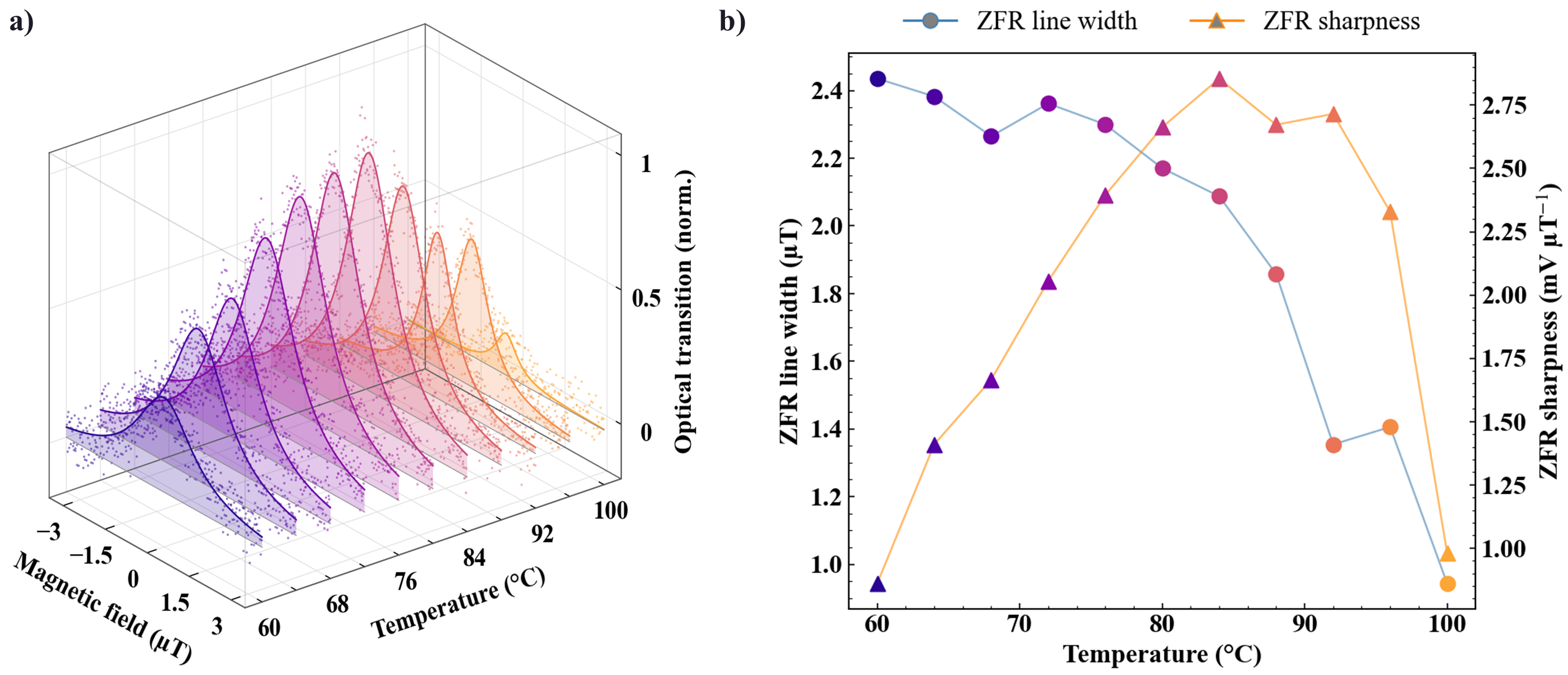}
\caption{Zero-field resonance characterization vs LWVC temperature, acquired with a pump power of 1 mW. (a) ZFR resonances as a function of the transverse magnetic field scan at different temperatures. (b) ZFR linewidth and sharpness as a function of temperature, showing an optimum at $84^\circ$C.}
\label{fig:ZFR_parameters}
\end{figure}

\begin{figure}[htbp]
\centering
\captionsetup{width=\columnwidth}
\includegraphics[width=\textwidth]{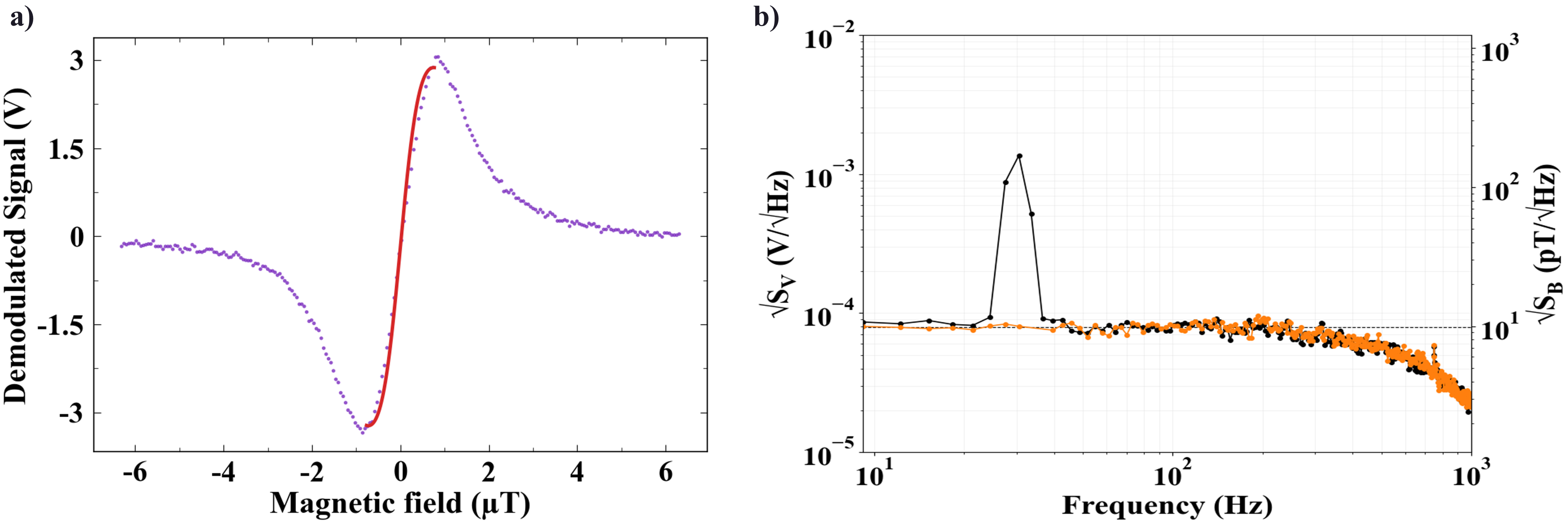}
\caption{Calibration and noise performance of the LWVC magnetometer. (a) Demodulated quadrature signal $V_Q$ recorded while scanning the transverse magnetic field (purple dots). The red line is a fit of Eq.~(\ref{eq:ZFR_dispersive}) around zero field, giving a slope of 8.07~mV/nT. (b) Noise spectrum of the lock-in output measured at zero field, without (orange) and with (black) a 30~Hz reference field. The left axis gives the voltage noise $\sqrt{S_V}$, and the right axis the corresponding field noise $\sqrt{S_B}$, obtained by dividing by the calibration slope from (a). The dashed line marks the noise floor, corresponding to a sensitivity of $\sim 9$~pT/$\sqrt{\mathrm{Hz}}$.}
\label{fig:ZFR_sensitivity}
\end{figure}

A sensitivity optimization in zero-field magnetometry is usually performed by maximizing 
the \emph{sharpness} of the zero-field resonance, defined as the ratio between the 
transmission peak amplitude and its FWHM linewidth, $(b-a)/\Delta B$. In a 
quasistatic approximation, the magnetic sensitivity is expected to improve with increasing sharpness, since a larger signal amplitude and narrower linewidth enhance the precision to changes in magnetic fields. As reported in Fig.~6, the experimental sharpness initially increases with increasing temperature, as the resonance amplitude increases while the linewidth decreases, reaching a maximum at $84^\circ$C, with the temperature measured using a thermocouple positioned close to the sensing chamber. 
A $3$\,kHz AC modulation field is applied through the bi-planar coils, and the photodiode signal is demodulated by the lock-in amplifier (time constant $100\,\mu$s) and recorded with a DAQ at a sample rate of $100$\,kS/s for an acquisition time of $0.33$\,s. The demodulated signal is a dispersive resonance (Fig.~\ref{fig:ZFR_sensitivity}(a)), fit to
\begin{equation}
V(B)=c+\frac{u}{2}\,\frac{(B-B_0)\,\Delta B}{(B-B_0)^2+\Delta B^2/4},
\label{eq:ZFR_dispersive}
\end{equation}
where $c$ is the voltage offset of the lock-in output, $u$ is the dispersive amplitude (the peak-to-peak voltage of the resonance), $B_0$ is the zero-crossing field, and $\Delta B$ is the FWHM linewidth, as in Eq.~(\ref{eq:ZFR_lorentzian}). The fit gives a slope at resonance of $\partial V/\partial B|_{B_0} = 2u/\Delta B = 8.07$~mV/nT. The magnetic noise is obtained by dividing the amplitude spectral density of the lock-in output, $\sqrt{S_V}$, by this slope, $\sqrt{S_B} = \sqrt{S_V}/(\partial V/\partial B)$ (Fig.~\ref{fig:ZFR_sensitivity}(b)). An 81~nT calibration field at 30~Hz appears as a clear peak in the spectrum.The noise floor is $\sim 7.3\times10^{-5}$~V/$\sqrt{\mathrm{Hz}}$, corresponding to a magnetic sensitivity of $\sim 9$~pT/$\sqrt{\mathrm{Hz}}$.

A comparable thermal dependence of the zero-field resonance (ZFR) signal has been reported in functionalized silicon-glass MEMS cells using a dual-chamber architecture with microstrainers and an interaction length of $L = 1.5$mm \cite{Raghavan2024}, achieving magnetic sensitivities down to $18\text{ fT}/\sqrt{\text{Hz}}$ in $^{87}\text{Rb}$ and $90\text{ fT}/\sqrt{\text{Hz}}$ in Cs MEMS \cite{Dawson2023}. In contrast, the described laser-welded Cs LWVC currently features a longer interaction length ($L = 9$mm). This shows a key physical trade-off between optical interaction length ($L$) and operating temperature ($T$), as the optical depth scales as $OD = n(T) \sigma(\nu) L$. In our $9$ mm long cell, strong optical absorption limits the optimal signal sharpness to $84 ^\circ\text{C}$, placing the operating point below the full spin-exchange relaxation-free (SERF) regime. While shortening $L$ reduces interaction volume, it allows increasing the operating temperature to exponentially boost atomic density $n$. This enables uniform optical pumping $R_p(z) \propto I(z)$ throughout the volume without rendering the cell optically thick. In this regard, Cs is particularly favorable: its significantly higher saturated vapor pressure compared to Rb enables target densities $n$ to be reached at substantially lower thermal budgets. By leveraging the 3D rapid-prototyping capability of FLICE, shortening $L$ to $\sim 1.5\text{ mm}$ will optimize this length-temperature balance, matching state-of-the-art sensitivities \cite{Gerginov2020,Tayler2022,Raghavan2024} without driving excessive heat loads. Furthermore, the microfluidic channel configurations inherent to FLICE \cite{Lucivero:22} open compelling opportunities for lab-on-a-chip quantum sensing \cite{Allert2022} and zero-to-ultralow-field nuclear magnetic resonance (ZULF-NMR) imaging. \cite{Bodenstedt2026}.


\section{Conclusions}
In summary, we have demonstrated a scalable manufacturing process of all-glass atomic vapor cells combining wafer-level 3D FLICE with localized, adhesive-free femtosecond-laser welding. Using the same fs laser source for dispenser pill ablation, we achieve outgassing-free hermetic sealing while selectively gettering oxygen and preserving a high $\text{N}_2$ buffer-gas pressure ($\approx 637\text{ Torr}$ at $90\,^\circ\text{C}$) suppressing wall-collision relaxation and enabling a single-beam ZFR-OPM to achieve peak signal sharpness at $84\,^\circ\text{C}$ and a magnetic sensitivity of $\sim 9\text{ pT}/\sqrt{\text{Hz}}$.
While FLICE provides three-dimensional design flexibility unconstrained by standard planar lithography, localized ultrafast laser microwelding enables room-temperature assembly without the thermal and material constraints of conventional silicon-glass anodic bonding.
Rather than competing solely on single-axis MEMS sensitivity metrics in the SERF regime \cite{Raghavan2024}, the primary value of this platform lies in its geometric and material versatility: full optical transparency, arbitrary channel and multi-chamber routing, and tunable optical path lengths that can be tailored to balance optical depth, polarization uniformity, and thermal load. 
Cs serves as an advantageous medium for this trade-off due to its higher vapor pressure at lower temperatures compared to other alkali species. 
Beyond magnetometry, the 3D versatility of the FLICE process and the robust wafer-scale laser-welding architecture provide a versatile pathway for microfabricated atomic clocks, frequency standards, and all-dielectric Rydberg-atom electrometry sensors.



\begin{backmatter}
\bmsection{Funding}
Work supported by European Union NextGenerationEU (PNRR MUR project PE0000023 -- NQSTI ), Research
(MUR) projects “Rita Levi Moltancini”—Bando 2021, AQUSENS and Q-SUD (Southern Centre for Quantum Innovation), under the Programma Nazionale Ricerca Innovazione e Competitività 2021–2027 (PN RIC),  and  “Budget MIUR - Dipartimenti di Eccellenza 2023 - 2027” (Law 232, 11 December 2016)
- Quantum Sensing and Modelling for One-Health (QuaSiModO)”.

\bmsection{Author contributions}
Y.T.M., P.C. and D.N. equally contributed to the work. R. V., V. T. and V.G.L. designed the vapor cells, Y.T.M., P.C., D.S. built the experimental setup and performed magnetometry measurements; D.N. performed filling, fs laser welding and activation; Y. T. M., P. C., R. V., D. N. and V.G.L wrote and edited the manuscript. V.G.L. supervised the research.

\bmsection{Acknowledgments} We thank  Jan R{\"u}cker, Theo Scholtes, Annalisa Volpe and Kostas Mouloudakis for useful discussions.

\bmsection{Disclosures}
The patent \cite{LWVCPatent} is exclusively licensed to QSENSATO Srl.




\bmsection{Data availability} Data underlying the results presented in this paper can be obtained from the authors upon reasonable request.













\end{backmatter}


\bibliography{sample}






\end{document}